\documentclass[pre,twocolumn,superscriptaddress,showpacs,amsmath,amssymb,floatfix]{revtex4-2}
\usepackage{graphicx}
\usepackage{bm}
\usepackage[colorlinks=true,linkcolor=blue,citecolor=blue,urlcolor=blue]{hyperref}

\newcommand{\Tr}{\operatorname{Tr}}
\newcommand{\sgn}{\operatorname{sgn}}
\newcommand{\cont}{c}
\newcommand{\cell}{\square}

\begin{document}

\title{Physical content of fictitious quantum statistics:\\ Lee--Yang zeros in the exchange parameter}

\author{Tommaso Morresi}
\author{Giovanni Garberoglio}
\affiliation{European Centre for Theoretical Studies in Nuclear Physics and Related Areas (ECT*), Fondazione Bruno Kessler, Trento, Italy}
\author{Yunuo Xiong}
\author{Hongwei Xiong}
\affiliation{Center for Fundamental Physics, Hubei Polytechnic University, Huangshi 435003, China}

\begin{abstract}
In the parametrized partition function $Z_N(\xi,\beta)$ of $N$ identical particles every pair exchange is weighted by a continuous
parameter $\xi$, which interpolates between bosons ($\xi=1$) and fermions ($\xi=-1$). $Z_N(\xi,\beta)$ is a polynomial in $\xi$, and its Lee--Yang
zeros have recently been related to the fermion sign problem. Although intermediate values of $\xi$ describe no physical particle, we show
that the zeros carry physical information on the interacting system. The points $\xi=-1/j$, at which $Z_N$ equals, up to a factor $j^{-N}$, the partition function of fermions with $j$ internal
states, are barriers that real zeros never cross, and the departure of the zeros from them measures fermion--boson energy gaps; complex pairs of
zeros are born at points fixed by the permutation group, which distinguish the excitation of independent particles from the dissociation of bound clusters; finally, the zero nearest to the point about which expansions in $\xi$ are made (in practice $\xi=0$), whose distance from that point is their radius of convergence, can be obtained from simulations at $\xi>0$ alone. We test these results on exactly solvable systems, including three particles with an Efimov spectrum, and with path-integral Monte Carlo simulations of the uniform electron gas, a $^4$He trimer, and liquid $^3$He. In the interacting fluids the
repulsion pushes the zeros outwards; for $^3$He it lowers from $2.3$ to about $1.7$\,K the temperature down to which an expansion about $\xi=0$ reaches the physical fermionic regime.

\end{abstract}

\maketitle

\section{Introduction}

Quantum Monte Carlo simulations of fermions are limited by the sign problem \cite{Troyer2005}: the antisymmetry of the wave function makes
the weights of the exchange configurations alternate in sign, and the statistical error grows exponentially with the number of particles and
with the inverse temperature. A strategy that has attracted considerable attention is to treat the exchange statistics as a continuous
parameter, in continuum systems \cite{Xiong2022JCP,Xiong2022PRE,Xiong2023PRE,Dornheim2023JCP,MorresiGarberoglio2025PRB,MorresiUEG2025PRB} and, more recently,
on the lattice \cite{Fan2026}.

Introducing a continuous parameter $\xi$, the parametrized partition function~\cite{Xiong2023PRE,Dornheim2023JCP,MorresiGarberoglio2025PRB} is
\begin{equation}\label{eq:Zxi}
Z_N(\xi,\beta)=\frac{1}{N!}\sum_{\pi\in S_N}\xi^{\,N-c(\pi)}\,\Tr\!\left[\hat P_\pi\,e^{-\beta\hat H}\right],
\end{equation}
where $\beta=1/T$ is the inverse temperature (we set $k_{\mathrm B}=1$ and, for helium, measure energies in kelvin), $S_N$ is the symmetric group of the $N!$ permutations of the particles, $c(\pi)$ is the number of cycles of the permutation $\pi$, $\hat P_\pi$ permutes the particles, and the trace runs over their spatial coordinates (internal states such as spin are discussed in Sec.~\ref{sec:theory}), so that every pair exchange carries a
weight $\xi$. Hereafter, $Z_{N,\beta}(\xi)$ denotes the polynomial in $\xi$ at fixed temperature. Thus $Z_N(1,\beta)$ and $Z_N(-1,\beta)$ are the partition functions of spinless (or spin-polarized) bosons and fermions, and $Z_N(0,\beta)$ that of
distinguishable particles.

For real $\xi\ge0$ all weights are positive and path-integral Monte Carlo (PIMC) simulations are free of the sign
problem; fermionic properties can then be obtained by extrapolating from $\xi\ge0$, or from a moderately negative $\xi$, to $\xi=-1$
\cite{Xiong2022JCP,Dornheim2023JCP,Dornheim2025JCTC,Dornheim2025JCP,Dornheim2026PRR,Xiong2026ens,MorresiGarberoglio2025PRB,MorresiUEG2025PRB}. This approach has given accurate results
for the warm dense electron gas, for normal liquid $^3$He, and for other systems at moderate degeneracy \cite{Dornheim2023JCP,Dornheim2025JCTC,MorresiUEG2025PRB,MorresiGarberoglio2025PRB}, and its convergence
has been analysed through the radius of convergence of a Taylor expansion in $\xi$ \cite{Dornheim2026PRR}.

Since $c(\pi)$ ranges from $1$ to $N$, $Z_N(\xi,\beta)$ is a polynomial in $\xi$ of degree $N-1$, and its $N-1$ roots in the complex $\xi$ plane, which in general depend on temperature, are Lee--Yang
zeros \cite{YangLee1952,LeeYang1952}. He \emph{et al.} \cite{He2026I,He2026II} showed that at zero temperature, where $Z_N$ is dominated by the bosonic ground state, the Lee--Yang $\xi$-zeros sit at
$\xi=-1/j$, $j=1,\dots,N-1$, studied how the zero attached to $\xi=-1$ moves at low temperature, and followed the zeros of a non-interacting model at finite temperature, where they also expressed the average sign as a product over the zeros. In this work we introduce the decomposition of the polynomial into universal sector polynomials and the concept of fences: the points
$\xi=-1/j$ ($j=1,2,\dots$), at which $Z_N(\xi,\beta)$ is proportional to the partition function of fermions with $j$ internal states (as shown for non-interacting particles in Ref.~\cite{ChinChaudhary2026}), cannot be crossed by real zeros; we classify the births of
complex pairs as a function of temperature and derive the relations that give their temperature and slope; and we obtain all the zeros of interacting systems from
simulations at $\xi>0$.

The values $\xi\ne\pm1$ do not correspond to physical particles, although at $\xi=\pm1/j$ ($j=2,3,\dots$) the polynomial coincides, up to a factor, with the partition function of fermions or bosons with $j$ internal states (Sec.~\ref{sec:theory}). Here we show that, nevertheless, the positions and the motion of the zeros encode physical properties of the interacting system, and that some of this information is exact. Our results hold for any
permutation-invariant, spin-independent Hamiltonian. We test them on exactly solvable systems and then follow the zeros in
small systems of the two prototypical interacting quantum fluids, which probe opposite kinds of interaction: the electron gas, with long-range
Coulomb repulsion, the reference system for the extrapolation methods \cite{Dornheim2023JCP,Dornheim2026PRR}; and helium, whose hard core and weak
attraction give the extremely weakly bound $^4$He dimer, the $^4$He trimer with its Efimov state, the unbound $^3$He dimer, and the Fermi liquid
$^3$He. For such small systems the whole polynomial $Z_N(\xi,\beta)$ can be obtained from PIMC simulations at positive $\xi$, so that the zeros
themselves are accessible.

The paper is organised as follows: Sec.~\ref{sec:theory} presents the general framework and Sec.~\ref{sec:ideal} non-interacting particles; Secs.~\ref{sec:drift}, \ref{sec:births} and \ref{sec:radius} treat the drift of the zeros from the fences, the births of complex pairs and the nearest zero, which sets the radius of convergence of expansions in $\xi$, and the appendices contain the derivation of the drift law and the accumulation of the zeros at large $N$.

\section{Theoretical framework}\label{sec:theory}

We consider $N$ identical particles (particles of several species, such as spin components with fixed
populations, are discussed in Sec.~\ref{sec:species}) and a Hamiltonian $\hat H$ that commutes with all permutations of the particles. Each eigenstate of $\hat H$ in the space of $N$
distinguishable particles can be chosen with a definite permutation symmetry. The possible symmetries (the irreducible representations of $S_N$) are labelled by
the partitions $\lambda=(\lambda_1\ge\lambda_2\ge\dots)$ of $N$, i.e.\ by the ways of writing $N$ as a sum of positive integers, and are drawn as Young
diagrams with $\lambda_r$ boxes in row $r$, $N$ boxes in total. The one-row diagram $\lambda=(N)$ is the totally symmetric (bosonic) sector and the one-column
diagram $\lambda=(1^N)$ the totally antisymmetric (fermionic) one.

The partition function of the sector $\lambda$ is
\begin{equation}\label{eq:Zlambda}
Z_\lambda(\beta)=\Tr\bigl[\hat\Pi_\lambda e^{-\beta\hat H}\bigr],\qquad \hat\Pi_\lambda=\frac{f^\lambda}{N!}\sum_{\pi\in S_N}\chi^\lambda(\pi)\,\hat P_\pi,
\end{equation}
where $\chi^\lambda(\pi)$ and $f^\lambda$ are the character and the dimension of the irreducible representation $\lambda$, $\hat P_\pi$ is the permutation operator of Eq.~\eqref{eq:Zxi}, and $\hat\Pi_\lambda$
projects onto the states of symmetry $\lambda$; $Z_\lambda(\beta)$ is thus the Boltzmann sum over these states, and $Z_{(N)}(\beta)=Z^{\mathrm B}(\beta)\equiv Z_N(1,\beta)$,
$Z_{(1^N)}(\beta)=Z^{\mathrm F}(\beta) \equiv Z_N(-1,\beta)$. By construction, the sector functions $Z_\lambda(\beta)$ do not depend on $\xi$; all the $\xi$ dependence is in the polynomials $P_\lambda(\xi)$
below. The sectors different from $(N)$ and $(1^N)$ have mixed symmetry: a wave function of symmetry $\lambda$ is obtained by symmetrizing over the particles in each row of the diagram and then antisymmetrizing over those in each column, so that it is neither symmetric nor antisymmetric. Mixed sectors are nevertheless physical, because they describe particles with spin or other internal states.

For instance, for a spin-independent $\hat H$ the wave function of $N$ spin-$\frac12$ fermions is a combination of products of a
spatial and a spin part. The symmetry of the spin part is a spin diagram $\mu$, a Young diagram listed by its row lengths; since its columns are antisymmetric and two spin states can antisymmetrize at most two particles, $\mu$ has at most two rows, $\mu=(N/2+S,N/2-S)$ for total spin $S$. Overall antisymmetry requires the spatial part to be antisymmetric where the spin part is symmetric: its diagram is the conjugate partition $\lambda=\mu^{\mathrm T}$, with rows and columns exchanged, i.e.\ $\lambda=(2^{N/2-S},1^{2S})$, where exponents denote repeated rows, as in $(1^N)$. More generally, for $d$ internal states the spin diagram has at most $d$ rows and the spatial one at most $d$ columns. 
\begin{figure}[t]
\centering
\includegraphics[width=0.85\columnwidth]{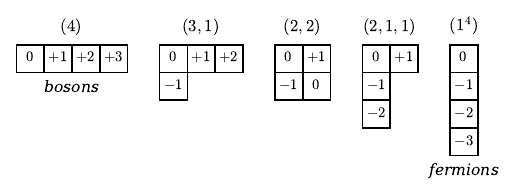}
\caption{Young diagrams of the permutation-symmetry sectors for $N=4$, with the content $c=s-r$ (column minus row) in each box. Each box
contributes a factor $1+c\,\xi$ to the polynomial $P_\lambda(\xi)$ of the sector, Eqs.~\eqref{eq:sectors} and \eqref{eq:Z4}.}
\label{fig:young}
\end{figure}
For $N=4$, the
spin diagrams $(4)$, $(3,1)$ and $(2,2)$ (corresponding respectively to $S=2$, $1$, $0$) give the spatial sectors $(1^4)$, $(2,1,1)$ and $(2,2)$: thus $Z_{(2,1,1)}(\beta)$ collects the
spatial states of four spin-$\frac12$ fermions with $S=1$, and $Z_{(2,2)}(\beta)$ those with $S=0$. The diagrams $\lambda$ of the spatial sectors for $N=4$, with their contents, are
shown in Fig.~\ref{fig:young}; the spin diagram of each sector is its conjugate.

Collecting the sector partition functions, the parametrized partition function is
\begin{align}
Z_N(\xi,\beta)&=\frac1{N!}\sum_{\lambda}Z_\lambda(\beta)\,P_\lambda(\xi),\label{eq:sectors}\\
P_\lambda(\xi)&=\prod_{\cell\in\lambda}\bigl(1+\cont_\cell\,\xi\bigr),\nonumber
\end{align}
where the sum runs over all Young diagrams with $N$ boxes (the partitions of $N$), the product over the boxes of the diagram and $\cont_\cell=s-r$ is the column index minus the row index of the box (its
content). Equation~\eqref{eq:sectors} follows by writing $\Tr[\hat P_\pi e^{-\beta\hat H}]=\sum_\lambda\chi^\lambda(\pi)Z_\lambda/f^\lambda$ and using the identity
$\sum_\pi\chi^\lambda(\pi)x^{c(\pi)}=f^\lambda\prod_{\cell\in\lambda}(x+\cont_\cell)$, which follows from the Frobenius and hook-content formulas
\cite{Macdonald1995,Stanley1999}. For $N=4$, reading the contents from Fig.~\ref{fig:young}, one obtains
\begin{align}
Z_4(\xi,\beta)=\tfrac1{24}\bigl[\,&Z_{(4)}(\beta)\,(1+\xi)(1+2\xi)(1+3\xi)\nonumber\\
+\,&Z_{(3,1)}(\beta)\,(1+\xi)(1+2\xi)(1-\xi)\nonumber\\
+\,&Z_{(2,2)}(\beta)\,(1+\xi)(1-\xi)\nonumber\\
+\,&Z_{(2,1,1)}(\beta)\,(1+\xi)(1-\xi)(1-2\xi)\nonumber\\
+\,&Z_{(1^4)}(\beta)\,(1-\xi)(1-2\xi)(1-3\xi)\,\bigr].\label{eq:Z4}
\end{align}
Every diagram other than $(N)$
contains a box of content $-1$, so that only bosons survive at $\xi=1$; every diagram other than $(1^N)$ contains a box of content $+1$, so that only fermions survive at $\xi=-1$.

From Eq.~\eqref{eq:sectors}, one can see that all the temperature dependence is in the sector partition functions, while all the $\xi$ dependence is in universal polynomials. The bosonic polynomial
$P_{(N)}(\xi)=\prod_{k=1}^{N-1}(1+k\xi)$ has its roots at $\xi=-1/j$, $j=1,\dots,N-1$. If the ground state is non-degenerate (which, for a positive
imaginary-time propagator, implies that it is nodeless and therefore symmetric under all permutations of the particles, i.e.\ bosonic \cite{LiebSeiringer2010}), the bosonic term $Z^{\mathrm B}(\beta)P_{(N)}(\xi)$ dominates as $T\to0$ at every $\xi$ except near the roots of $P_{(N)}$, so that the zeros
tend to $-1/j$, recovering the result of Ref.~\cite{He2026I}.

A first consequence concerns particles with $d$ internal states (e.g.\ $d=2$ for spin $\frac12$). If the Hamiltonian does not act on them (SU($d$)-invariant), the trace of a permutation over the internal space is $d^{c(\pi)}$, which is the spin factor of PIMC
\cite{Ceperley1995,Lyubartsev1993}. Since $\xi^{N-c(\pi)}d^{c(\pi)}=d^N(\xi/d)^{N-c(\pi)}$, the full trace over spatial and internal coordinates with exchange weight $\pm1$ is the spatial polynomial of Eq.~\eqref{eq:Zxi} at $\xi=\pm1/d$. Combined with $\sgn(\pi)=(-1)^{N-c(\pi)}$ this gives the two exact identities
\begin{equation}\label{eq:SUj}
\begin{aligned}
Z_N(-1/d,\beta)&=d^{-N}\,Z^{\mathrm F,(d)}_N(\beta),\\
Z_N(1/d,\beta)&=d^{-N}\,Z^{\mathrm B,(d)}_N(\beta),
\end{aligned}
\end{equation}
where $Z^{\mathrm F,(d)}_N(\beta)$ and $Z^{\mathrm B,(d)}_N(\beta)$ are the partition functions of $N$ fermions and of $N$ bosons with $d$ internal states,
summed over the internal states. Electrons and $^3$He atoms are therefore at $\xi=-1$ with fixed spin populations and exchanges only within each component, and at $\xi=-\tfrac12$ if all $N$ particles are treated as a single species with the spin summed over (Sec.~\ref{sec:species}). Large $d$ may describe SU($d$)-symmetric atomic
gases \cite{Cazalilla2014}. For non-interacting particles this identity has recently been obtained from the grand-canonical generating function, and the ground states at $\xi=-1/d$ have been interpreted as parafermions of order $d$ \cite{ChinChaudhary2026}.
Furthermore, for non-interacting particles the integrand of $Z_N(\xi,\beta)$ is the so-called $\alpha$-determinant $\sum_\pi\alpha^{N-c(\pi)}\prod_iA_{i\pi(i)}$, with $\alpha=\xi$, of the positive semidefinite matrix $A_{ij}=\langle\mathbf r_i|e^{-\beta\hat h}|\mathbf r_j\rangle$ ($\hat h$ the one-body Hamiltonian and $\mathbf r_i$ the position of particle $i$), and the same assignment of one of $d$ states to each cycle shows that such a determinant is non-negative at $\alpha=-1/d$ \cite{VereJones1988,ShiraiTakahashi2003,Shirai2007}. Equation~\eqref{eq:SUj} extends this to the full interacting trace, at every temperature and for any spin-independent interaction.

Equation~\eqref{eq:SUj} holds for every integer $d$, whatever the actual number of internal states of the particles: the polynomial is the same, and the real particles only select which point is physical. Taking $d=j$, $Z_N(-1/j,\beta)=j^{-N}Z^{\mathrm F,(j)}_N(\beta)>0$: the polynomial is positive at
every $\xi=-1/j$, $j=1,2,\dots$ (and at $\xi=0$). Hence no zero ever lies on these points, the number of real zeros between two consecutive ones, $-1/j$ and $-1/(j+1)$, is even, and a real zero can become complex only by colliding with another real zero of the same interval. We call the points $-1/j$ \emph{fences} and $j$ the fence index: $d$ counts the internal states of the particles under study, while $j$ labels points of the $\xi$ axis, which exist whatever $d$ is. The fences accumulate at $\xi=0$ and exist only at integer $j$, the dimension of an internal space; at $T=0$ only those with $j\le N-1$ hold a zero, but all of them block crossings. The interval $(-\infty,-1)$ is bounded by a single fence. For a positive imaginary-time propagator all the coefficients of $Z_{N,\beta}(\xi)$ are non-negative (Sec.~\ref{sec:pimc}), so that no zero lies on the positive real axis; and since $Z_{N,\beta}(\xi)\simeq a_{N-1}\xi^{N-1}$, with a leading coefficient $a_{N-1}>0$ given by the $N$-cycles, as $\xi\to-\infty$, the interval $(-\infty,-1)$ contains an odd number of real zeros for even $N$ and an even number, possibly none, for odd $N$.

At low temperature, the way in which a zero leaves its fence measures an energy gap. We label by $z_j$ the zero that tends to the fence $-1/j$ as $T\to0$ ($j\le N-1$); its drift measures the gap $\Delta_j$ of the fermions with $j$ internal states ($j$-component fermions) that live on that fence. Let $\Delta_j=E_0^{\mathrm F}(N,j)-E_0^{\mathrm B}(N)$ be the difference between the ground-state
energies of $j$-component fermions and of bosons. Here $E_0^{\mathrm F}(N,j)$ is the lowest energy of $N$ fermions with $j$ internal states,
over all their spin configurations (for $j=2$, the lowest over all total spins $S$), and $E_0^{\mathrm B}(N)$ that of $N$ bosons, all of which
exchange; $E_0^{\mathrm B}(N)$ does not depend on the internal states, because the bosonic ground state is spatially symmetric. Equivalently, $\Delta_j$ is the lowest energy in the sectors with at most $j$ columns, measured from
the bosonic ground state; it vanishes for $j\ge N$, when the fermions can antisymmetrize entirely in the internal space. Writing $Z_N(\xi,\beta)=Z^{\mathrm B}(\beta)P_{(N)}(\xi)/N!+R(\xi,\beta)$, where $R$ collects all the other sectors, and expanding around the simple root $-1/j$ of $P_{(N)}$, where $R(-1/j,\beta)=Z_N(-1/j,\beta)$ is given
by Eq.~\eqref{eq:SUj}, one finds (Appendix~\ref{app:derivations}) for the zero $z_j$ that tends to $-1/j$
\begin{align}
z_j+\frac1j&=(-1)^{N-j}K_{N,j}\,\frac{Z^{\mathrm F,(j)}_N(\beta)}{Z^{\mathrm B}(\beta)}\,\bigl[1+o(1)\bigr]\nonumber\\
&=(-1)^{N-j}K_{N,j}\,g_j\,e^{-\Delta_j/T}\,\bigl[1+o(1)\bigr],\quad T\to0,\label{eq:drift}
\end{align}
where $K_{N,j}=N!/[j^3(j-1)!(N-1-j)!]$ and $g_j$ is the ground-state degeneracy of the $j$-component fermions. For $j=1$ this gives the prefactor of the asymptotic law of
Ref.~\cite{He2026I}.

Equation~\eqref{eq:drift} has two consequences. First, the zero $z_j$ measures the difference between the ground-state energies of the same Hamiltonian for two \emph{different}
statistics. The excitation energies $\varepsilon$ of the bosons, collective or not, enter only through
$Z^{\mathrm B}(\beta)$, as corrections of relative order $e^{-\varepsilon/T}$ contained in $[1+o(1)]$: they do not set the rate of the drift. Second, the sign of the prefactor fixes the direction of motion: the real zeros leave the fences in
the pairs $\{z_{N-1},z_{N-2}\},\{z_{N-3},z_{N-4}\},\dots$, while for even $N$ the zero $z_1$ moves alone into $(-\infty,-1)$, consistently with the
observations of Ref.~\cite{He2026II}.

Finally, since the leading coefficient cancels in $\ln Z_{N,\beta}(\xi)-\ln Z_{N,\beta}(1)$, every thermodynamic quantity along
the real axis is a sum over the zeros, which we denote by $z_k$, $k=1,\dots,N-1$. With $\dot z_k=\partial_\beta z_k$ (a derivative with respect to $\beta$, not $T$), one can get
\begin{align}
E_N(\xi)-E_N(1)&=\sum_k\dot z_k\,\frac{1-\xi}{(\xi-z_k)(1-z_k)},\label{eq:energy}\\
\langle s\rangle\equiv\frac{Z^{\mathrm F}(\beta)}{Z^{\mathrm B}(\beta)}&=\prod_k\frac{z_k+1}{z_k-1},\label{eq:sign}
\end{align}
where the product formula for the average sign $\langle s\rangle$ was given in Ref.~\cite{He2026II}. Equation~\eqref{eq:sign} follows by
evaluating $Z_{N,\beta}(\xi)=a_{N-1}(\beta)\prod_k(\xi-z_k)$ at $\xi=\pm1$.
More generally, $Z_{N,\beta}(\xi)/Z_{N,\beta}(1)=\prod_k(\xi-z_k)/(1-z_k)$, and the average sign of a simulation
at $\xi<0$ is $Z_{N,\beta}(\xi)/Z_{N,\beta}(|\xi|)=\prod_k(\xi-z_k)/(|\xi|-z_k)$. At $\xi=-1$, Eq.~\eqref{eq:energy} reads
\begin{equation}\label{eq:EF}
E^{\mathrm F}(\beta)=E^{\mathrm B}(\beta)+\sum_k\frac{2\dot z_k}{z_k^2-1},
\end{equation}
i.e.\ the fermionic energy is the bosonic one, which is free of the sign problem,
plus a correction carried entirely by the zeros and their motion with temperature, which can in principle be obtained from simulations at
$\xi>0$, provided the zeros are accurately determined at neighbouring temperatures.

Considering an expansion of $\ln Z_{N,\beta}(\xi)$, or of an observable, in powers of $\xi-\xi_0$ about a real point $\xi_0$, one can see that at fixed $\beta$, $\ln Z_{N,\beta}(\xi)$ and all its
derivatives are analytic in the disk centred at $\xi_0$ that extends to the nearest zero. The radius of convergence of the expansion, discussed for $\xi_0=0$ in Ref.~\cite{Dornheim2026PRR}, is therefore
\begin{equation}\label{eq:radius}
r(\xi_0)=\min_k|z_k-\xi_0|,
\end{equation}
and the expansion about a real $\xi_0>-1$, evaluated at the fermionic point $\xi=-1$, converges if $r(\xi_0)>1+\xi_0$ (the distance from $\xi_0$
to $-1$) and diverges if $r(\xi_0)<1+\xi_0$.

When the nearest zeros are a complex-conjugate pair, with $z_k-\xi_0=r e^{\pm i\phi}$, the expansion coefficients of order $K$ behave asymptotically as $r^{-K}\cos(K\phi+\phi_0)$, with $\phi_0$ a phase that depends on the observable; the oscillating
coefficients observed at strong degeneracy \cite{Dornheim2026PRR} are naturally interpreted in this way. For a finite $N$ the polynomial
$Z_{N,\beta}(\xi)=\sum_Ka_K(\beta)\xi^K$ is of finite degree $N-1$, and $Z_{N,\beta}(-1)$ follows from its coefficients whatever $r$ is; the radius then controls the sensitivity of
this reconstruction. For an expansion about $\xi_0=0$, when all zeros lie far outside the unit disk, the coefficients decrease rapidly with $K$ (roughly as $|z|^{-K}$) and $Z_{N,\beta}(-1)$ is fixed by the
low orders.
When a zero lies inside it, the high orders contribute comparably and cancel against the low ones, so that the statistical errors of the least
sampled coefficients are amplified: this is the sign problem seen through the zeros. Extrapolations that fit an observable over a window of
$\xi\ge0$ are not Taylor expansions, but they continue the same analytic function to $\xi=-1$; the nearest zero does not set a sharp limit for
them, but it indicates how well conditioned the continuation is.

\subsection{Several species}\label{sec:species}

In Eq.~\eqref{eq:SUj} the internal states are summed over: for spin $\frac12$,
$Z^{\mathrm F,(2)}_N(\beta)=\sum_{N_\uparrow=0}^{N}Z(N_\uparrow,N-N_\uparrow;\beta)$, with $Z(N_\uparrow,N_\downarrow;\beta)$ the partition function
at fixed populations. A single-species simulation at $\xi=-\frac12$ thus gives, up to the factor $2^{-N}$, the partition function of spin-$\frac12$ fermions whose total spin fluctuates (each
permutation cycle carries one spin, summed analytically); for large $N$ it coincides, per particle, with the fixed-population ensemble. Fixed
populations, with a weight $\xi$ for every exchange within a component, are described by the same construction with the group
$S_{N_\uparrow}\times S_{N_\downarrow}$: one Young diagram per species, the same fences and the same meaning of the radius of convergence; $\xi=-1$
gives the fermions at fixed polarization and $\xi=1$ bosons that do not mix. The gaps $\Delta_j$ are unchanged, since the nodeless bosonic ground
state has the same energy whether or not the species exchange.

\subsection{Zeros from PIMC simulations}\label{sec:pimc}

To estimate the zeros from PIMC simulations, we write $Z_{N,\beta}(\xi)=\sum_{K=0}^{N-1}a_K\xi^K$ at fixed $\beta$, where the coefficient
$a_K=\frac1{N!}\sum_{\pi:\,N-c(\pi)=K}\Tr[\hat P_\pi e^{-\beta\hat H}]\ge0$ collects the permutations with $K$ pair exchanges. In a PIMC
simulation at $\xi>0$, which we perform with a worm-algorithm code \cite{Boninsegni2006, MorresiGarberoglio2025JLTP,spada_2022}, the probability of sampling a closed configuration with $K$
exchanges is therefore $p_K(\xi)=a_K\xi^K/Z_{N,\beta}(\xi)$, so that each run gives
\begin{equation}\label{eq:coeffs}
\ln\frac{a_K}{a_0}=\ln\frac{p_K(\xi)}{p_0(\xi)}-K\ln\xi .
\end{equation}
A run at a given $\xi$ samples only a window of $K$ (low orders for small $\xi$, high orders for $\xi>1$), so we combine runs at several
$\xi$ with inverse-variance weights, as in multi-histogram re-weighting (cf.\ the re-weighting estimator of Ref.~\cite{Dornheim2025JCP}; a finer
binning by conjugacy class, with fitted models for the unsampled classes, is used in Ref.~\cite{Frost2026}). The zeros of $\sum_K(a_K/a_0)\xi^K$
are computed in multiple-precision arithmetic, since the coefficients span many orders of magnitude; when the highest orders are not sampled,
the polynomial is truncated. For the systems of this work dropping one further order changes the nearest zero by a few percent at most. For larger systems this must be checked: for the ideal Bose gas near condensation (density of Fig.~\ref{fig:pinching}, $N=256$, $T=2.8$\,K) omitting the orders that carry a weight of order $10^{-5}$ at $\xi\simeq\operatorname{Re}z$ shifts the imaginary part of the nearest zero by $5$--$17\%$, and histograms of $5\times10^{6}$ independent configurations still underestimate it by about $10\%$. In liquid $^4$He the repulsion cuts off this tail (Sec.~\ref{sec:concl}). For several species $K$ is the
total number of exchanges. Since every run must give the same $a_K$, the spread of the estimates obtained at different $\xi$ and seeds tests
equilibration: the square root of its $\chi^2$ per degree of freedom rescales the naive errors of $p_K$ (exchange configurations decorrelate
slowly), and the errors of the zeros follow from a parametric bootstrap. Since the zeros are non-linear functions of the coefficients, their
estimates are also biased at finite statistics: for synthetic histograms drawn from the exact ideal-gas polynomial ($N=8$ and $16$, three values of $\xi$
and about $6\times10^4$ independent configurations per temperature), the nearest zero is displaced towards the real axis by up to about half of its statistical error, and the
displacement vanishes as the statistics grow. As an independent check, a run at a negative $\xi$ measures the
average sign directly, to be compared with $Z_{N,\beta}(\xi)/Z_{N,\beta}(|\xi|)$ from the runs at $\xi>0$.

\section{Non-interacting particles}\label{sec:ideal}

\begin{figure*}[t]
\centering
\includegraphics[width=\textwidth]{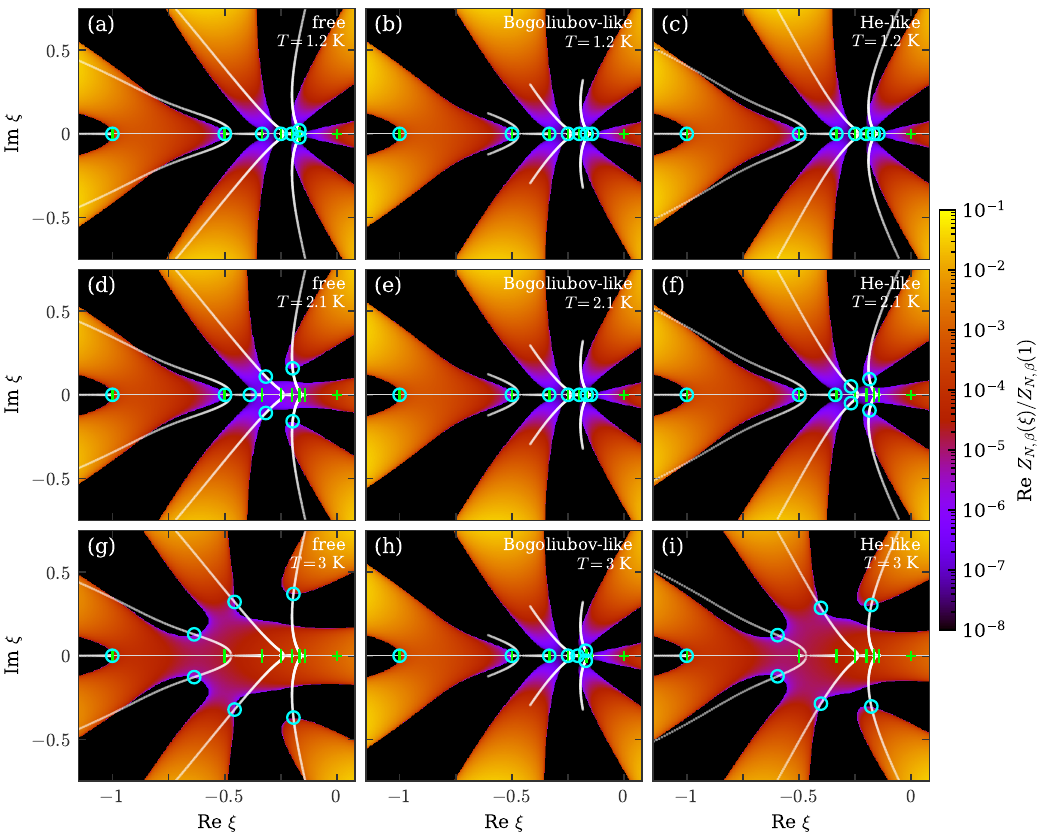}
\caption{$\operatorname{Re}Z_{N,\beta}(\xi)/Z_{N,\beta}(1)$ in the complex $\xi$ plane for $N=8$ non-interacting particles in a periodic box of side
$L=6$\,\AA, at $T=1.2$\,K (a)--(c), $2.1$\,K (d)--(f) and $3$\,K (g)--(i), for the free (left), Bogoliubov-like (centre) and He-like (right) dispersions,
Eqs.~\eqref{eq:disp_free}--\eqref{eq:disp_he}. Logarithmic colour scale; black: values below $10^{-8}$ or negative. Circles: zeros at the given $T$; white dots:
trajectories of the zeros for $0.3<T<6$\,K; ticks: fences $\xi=-1/j$; cross: $\xi=0$.}
\label{fig:ideal}
\end{figure*}

\begin{figure*}[t]
\centering
\includegraphics[width=\textwidth]{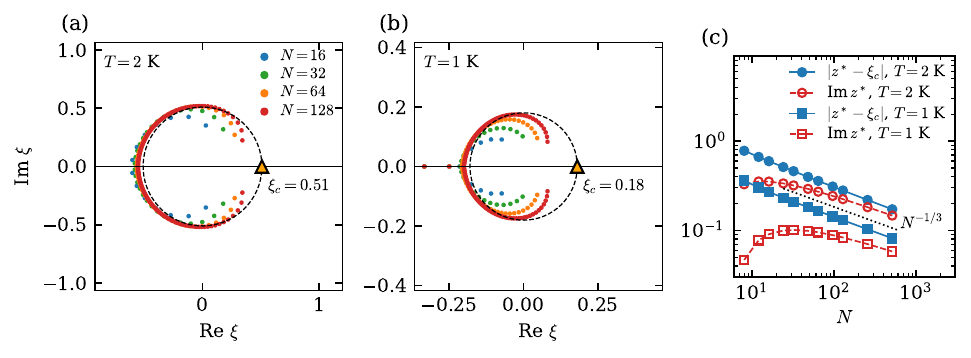}
\caption{Free particles ($^4$He mass) at fixed density $\rho=0.02182$\,\AA$^{-3}$. (a), (b) Zeros of $Z_{N,\beta}(\xi)$ for $N=16$, $32$, $64$ and $128$
at $T=2$ and $1$\,K; triangle: grand-canonical condensation point $\xi_c$, Eq.~\eqref{eq:xic}; dashed: the circle $|\xi|=\xi_c$. (c) Distance
from $\xi_c$ and imaginary part of the zero closest to $\xi_c$ versus $N$, up to $N=512$; dotted: $N^{-1/3}$.}
\label{fig:pinching}
\end{figure*}

For non-interacting particles $Z_N(\xi,\beta)$ follows from the recursion $Z_N(\xi,\beta)=N^{-1}\sum_{l=1}^{N}\xi^{l-1}S(l)Z_{N-l}(\xi,\beta)$ ($Z_0=1$), with
$S(l)=\sum_{\mathbf q}e^{-l\beta\varepsilon(q)}$ the sum over the single-particle states (wave vectors $\mathbf q$ of the box) \cite{BorrmannFranke1993}, applied to the polynomial coefficients; the same structure, with the
single-particle traces replaced by ring-polymer weights, underlies bosonic and fermionic path-integral molecular dynamics
\cite{Hirshberg2019,Hirshberg2020,FeldmanHirshberg2023}. We compare three single-particle dispersions: free particles, a Bogoliubov-like spectrum, and a He-like spectrum with a
phonon--maxon--roton shape,
\begin{align}
\varepsilon_0(q)&=\hbar^2q^2/2m,\label{eq:disp_free}\\
\varepsilon_{\mathrm{Bog}}(q)&=\bigl[(\hbar cq)^2+\varepsilon_0(q)^2\bigr]^{1/2},\label{eq:disp_bog}\\
\varepsilon_{\mathrm{He}}(q)&=\bigl[A\,x\sin(bx)+\varepsilon_0(q)^2\bigr]^{1/2},\label{eq:disp_he}
\end{align}
with $c=180$\,m/s, $A=217.8$\,K$^2$, $b=2.45$, $x=q/q_0$ and $q_0=1.0891$\,\AA$^{-1}$ (the value of $(6\pi^2\rho)^{1/3}$ for liquid $^4$He), which has a maximum of $13.9$\,K at
$q=1.02$\,\AA$^{-1}$ and a minimum of $9.6$\,K at $q=1.70$\,\AA$^{-1}$.

Figure~\ref{fig:ideal} shows $\operatorname{Re}Z_{N,\beta}(\xi)/Z_{N,\beta}(1)$ in the complex plane for $N=8$ non-interacting particles (for later comparison with helium we take the $^4$He mass; their statistics is set by $\xi$) in a periodic box, at three
temperatures and for the three dispersion relations, together with the zeros and their trajectories in temperature. All the exact statements of the previous section are visible. At low $T$ the zeros sit at $-1/j$ [panels (b), (c), (e)]; real zeros never cross a fence; they leave the real axis in
the predicted pairs, starting from the fences closest to the origin, while the zero attached to $-1$ moves below $-1$ alone. The figure also
anticipates the main observation of Sec.~\ref{sec:births}: the three dispersions lead to very different birth temperatures (at $T=2.1$\,K the
free and He-like spectra have two complex pairs and the Bogoliubov-like one has none; the latter forms its first pair only near $2.4$\,K), but the trajectories leave the real axis at nearly
the same points.

For larger $N$ the zeros acquire the meaning they have in the original Lee--Yang theory. For non-interacting particles the grand-canonical
generating function of the canonical partition functions of Eq.~\eqref{eq:Zxi} follows from the recursion above,
\begin{equation}\label{eq:GC}
\sum_{N\ge0}e^{\beta\mu N}Z_N(\xi,\beta)=\prod_{\mathbf q}\bigl[1-\xi e^{-\beta(\varepsilon(q)-\mu)}\bigr]^{-1/\xi}
\end{equation}
\cite{ChinChaudhary2026}, which reduces to the Bose and Fermi functions for $\xi=\pm1$. The mean occupations are in general
$[e^{(\varepsilon-\mu)/T}-\xi]^{-1}$, so that for $\xi>0$ the chemical potential cannot exceed $\mu_c=-T\ln\xi$
\cite{MorresiGarberoglio2025PRB}. At $\mu=\mu_c$ the occupations become $\xi^{-1}(e^{\varepsilon/T}-1)^{-1}$, and the largest density of thermal
(non-condensed) particles is $n_{\mathrm{th}}(T)/\xi$, where $n_{\mathrm{th}}(T)=\zeta(3/2)/\lambda_T^3$ is the thermal density of the ideal Bose gas at $\mu=0$, $\lambda_T$ being the thermal wavelength. The gas therefore
condenses when its density $\rho$ exceeds $n_{\mathrm{th}}/\xi$, that is, for
\begin{equation}\label{eq:xic}
\xi>\xi_c(T)=\frac{n_{\mathrm{th}}(T)}{\rho}=\Bigl(\frac{T}{T_0}\Bigr)^{3/2},
\end{equation}
where $T_0$, defined by $n_{\mathrm{th}}(T_0)=\rho$, is the condensation temperature of the Bose gas ($\xi=1$); for the $^4$He mass at $\rho=0.02182$\,\AA$^{-3}$, $T_0=3.135$\,K, so that
$\xi_c=0.51$ at $2$\,K and $0.18$ at $1$\,K.

At fixed density the zeros of the canonical $Z_{N,\beta}(\xi)$ approach this point as $N$ grows
(Fig.~\ref{fig:pinching}): the complex zeros accumulate near the circle $|\xi|=\xi_c$ (at $N=128$ the median of their moduli is within $6\%$ of
$\xi_c$), and the distance of the zero closest to $\xi_c$ decreases approximately as $N^{-1/3}$, i.e.\ as the inverse box size $L^{-1}$. This is the finite-size scaling $L^{-1/\nu}$ of the zeros near a critical point, with $\nu=1$ for the ideal Bose gas, which belongs to the universality class of the spherical model \cite{GuntonBuckingham1968}. At $T=T_0$, where $\xi_c=1$, the leading zero
approaches $\xi=1$ itself, and its imaginary part decreases by the factors $1.179$, $1.225$, $1.246$ and $1.256$ for each doubling of $N$ from
$16$ to $256$, approaching $2^{1/3}\simeq1.260$, i.e.\ $L^{-1/\nu}$ with $\nu=1$. Below $T_0$ the
imaginary part, which sets the width in $\xi$ over which the finite system rounds off the transition, decreases more slowly, but its local exponent grows with $N$ (to $0.27$ at $1$\,K and $0.31$ at $2$\,K between $N=256$ and $512$), consistently with corrections to scaling at these sizes. On the negative axis,
instead, the real zeros remain pinned to the fences. Condensation at $\xi>\xi_c$ is the origin of the non-analytic behaviour of observables at
positive $\xi$ discussed in Ref.~\cite{MorresiGarberoglio2025PRB}.

A continuum saddle-point argument (Appendix~\ref{app:stokes}) shows that the zeros accumulate on a closed curve through $+\xi_c$ that lies within about $5\%$ of this circle and crosses the negative axis at $\xi_*\simeq-1.054\,\xi_c$.

\section{Fermion--boson energy gaps from the drift of the zeros}\label{sec:drift}

This section tests the drift law, Eq.~\eqref{eq:drift}, on interacting systems. We start from $N=2$, for which the polynomial has a single zero and everything can be written explicitly. The centre-of-mass motion factorizes, and exchanging the two particles is equivalent to inverting
their relative coordinate, $\mathbf r\to-\mathbf r$. The relative eigenstates have definite angular momentum $l$ and parity $(-1)^l$; let
$Z_{\mathrm e}(\beta)=\sum_{l\ \mathrm{even}}(2l+1)\sum_ne^{-\beta E_{nl}}$ and $Z_{\mathrm o}(\beta)=\sum_{l\ \mathrm{odd}}(2l+1)\sum_ne^{-\beta E_{nl}}$ be the
Boltzmann sums over the even and odd relative states, $E_{nl}$ being the relative energies. Then $Z_2(\xi,\beta)\propto(Z_{\mathrm e}+Z_{\mathrm o})+
\xi(Z_{\mathrm e}-Z_{\mathrm o})$, and
\begin{equation}\label{eq:N2}
z_1=-\frac{Z_{\mathrm e}+Z_{\mathrm o}}{Z_{\mathrm e}-Z_{\mathrm o}},\quad
\langle s\rangle=\frac{Z_{\mathrm o}}{Z_{\mathrm e}},\quad
|z_1+1|\simeq2\,\frac{g_{\mathrm o}}{g_{\mathrm e}}\,e^{-\Delta/T},
\end{equation}
where the last expression holds at low $T$, $\Delta$ is the energy difference between the lowest odd and the lowest even relative state, and
$g_{\mathrm o}$, $g_{\mathrm e}$ are their degeneracies ($g_{\mathrm e}=1$ for an $s$ state and $g_{\mathrm o}=3$ for a $p$ state).

The single zero always lies below the fermionic fence: $Z_{2,\beta}(\xi)$ is linear, with slope proportional to $Z_{\mathrm e}-Z_{\mathrm o}$, which is in turn proportional to $\Tr[\hat P_{12}e^{-\beta\hat H}]\ge0$ for a positive imaginary-time propagator, and positive at the fence, where it is proportional to $Z_{\mathrm o}$, so that $z_1<-1$ at every temperature (with a magnetic field, or other complex phases, the propagator is not positive and this need not hold). As $T\to0$ the zero approaches $-1$ with the gap $\Delta$. At high temperature, $Z_{\mathrm e}-Z_{\mathrm o}$ is the parity-alternating sum over partial waves that enters the
exchange part of the second virial coefficient \cite{BethUhlenbeck1937}, so that $z_1$ also encodes scattering information. No complex
pair can be born for $N=2$, since there is a single zero.

\begin{figure}[t]
\centering
\includegraphics[width=\columnwidth]{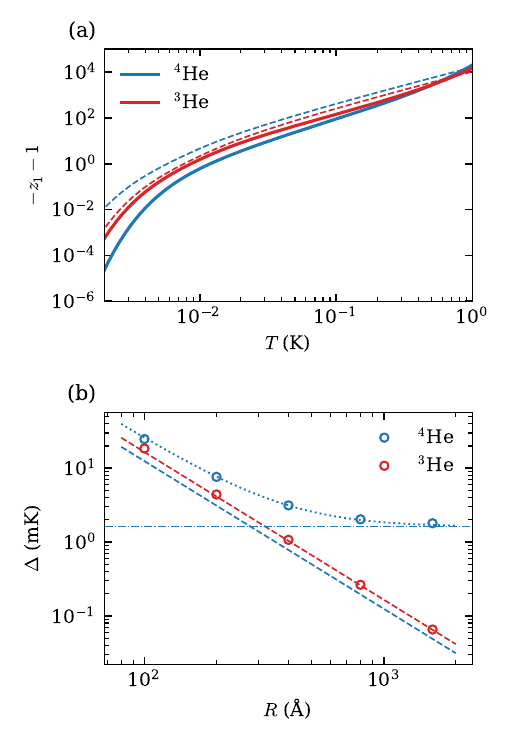}
\caption{(a) Zero $z_1$ of two $^4$He (blue) and two $^3$He atoms (red) in a spherical cavity of radius $R=100$\,\AA\ versus $T$; dashed: free
particles of the same mass in the same cavity. (b) Gap $\Delta$ obtained from the low-temperature drift of $z_1$, Eq.~\eqref{eq:N2}, versus $R$
(symbols); dash-dotted: $^4$He dimer binding energy; dotted: binding energy plus the lowest free $p$ level; dashed: free-particle gap $\hbar^2(x_{1,1}^2-\pi^2)/(mR^2)$, where $x_{1,1}\simeq4.493$ is the first zero of the spherical Bessel function $j_1$.}
\label{fig:dimer}
\end{figure}

Helium is a paradigm of few-body universality: the $^4$He dimer is extremely weakly bound and its few-body clusters are well described by effective field theories built on the two- and three-body scales \cite{Bazak2016,Bazak2019,Madeira2021,Wu2026,Madeira2026}. We solved the relative motion of two $^4$He atoms interacting through the potential of Ref.~\cite{Czachorowski2020} in a hard spherical cavity
of radius $R$, partial wave by partial wave. The dimer has $E=-1.6105$\,mK for $R\ge800$\,\AA. A fit of $\ln|z_1+1|$ versus $1/T$ returns
$\Delta=24.870$\,mK for $R=100$\,\AA\ (exact $24.867$\,mK, the dimer energy plus the lowest $p$-wave level) and $7.652$\,mK for $R=200$\,\AA\ (exact
$7.651$\,mK), with prefactor $6.015$ against $2g_{\mathrm o}/g_{\mathrm e}=6$ [Fig.~\ref{fig:dimer}(a)]. As $R\to\infty$ the $p$-wave level reaches the
continuum threshold and $\Delta$ tends to the dimer binding energy [Fig.~\ref{fig:dimer}(b)]. Attraction also moves the zero far closer to
$-1$ than for free particles in the same cavity ($z_1\simeq-90$ versus $-410$ at $T=0.1$\,K, $R=100$\,\AA).

The same calculation for $^3$He, whose dimer is not bound, gives the opposite behaviour. The drift of the zero is again exponential, with the
exact gap (e.g.\ $\Delta=18.547$\,mK from the fit against $18.543$\,mK at $R=100$\,\AA), but now both the lowest $s$ and $p$ levels belong to the
continuum and $\Delta\propto R^{-2}$, approaching the free-particle value [Fig.~\ref{fig:dimer}(b)]: $\Delta R^2=167.4$\,K\,\AA$^2$ at
$R=1600$\,\AA, against $166.0$\,K\,\AA$^2$ without interaction. The residual difference is the shift of the $s$ level by the interaction; writing the
$s$ level as $\hbar^2\pi^2/[m(R-a)^2]$ it gives the $^3$He--$^3$He scattering length (see also Ref.~\cite{MacedoLima2023} for standard methods), $a=-7.25$\,\AA, stable to $0.03$\,\AA\ for $R=400$--$1600$\,\AA, in agreement with the value $-7.26$\,\AA\ obtained by solving the
zero-energy Schr\"odinger equation with the same potential. The single zero of $Z_{2,\beta}(\xi)$ thus returns the binding energy of a bound pair or the
scattering length of an unbound one.

\section{Births of complex pairs and competing channels}\label{sec:births}

In a simulation the drift is not a practical observable: its amplitude in
Eq.~\eqref{eq:drift}, $Z^{\mathrm F,(j)}_N(\beta)/Z^{\mathrm B}(\beta)$, is the average sign of $j$-component fermions, so that resolving the departure of a zero
from its fence is as hard as the sign problem itself. In simulations the information is carried instead by the births of complex pairs and by the
nearest zero, which are discussed in this and in the next section.

By the fence property, a complex pair is born when two real zeros of the same interval collide at a temperature $T^*$ and a point $\xi^*$. Generically
the two zeros meet with a square-root behaviour, $z\simeq\xi^*\pm[\kappa\,(T^*-T)]^{1/2}$ with $\kappa\neq0$ (a fold, or saddle-node,
bifurcation), so that $(\operatorname{Im}z)^2\propto T-T^*$ just above $T^*$. Pairs are first born for $N=3$; they were observed numerically
for non-interacting particles in Ref.~\cite{He2026II}. Here we show that their positions are fixed by the permutation group, and that $T^*$ and the
slope of $(\operatorname{Im}z)^2$ measure physical quantities.

The idea is simple. Near a birth, $Z_N(\xi,\beta)$ is dominated by two contributions with a different dependence on $\xi$, and temperature
only sets their relative weight. The zeros then move with $T$ along a curve fixed by the two $\xi$-dependences, and the point where two of them
collide is a pure number. Two ingredients give these $\xi$-dependences.

\emph{(a) Particles in the same state.} If $m$ particles occupy the same non-degenerate state (the lowest single-particle level, or a bound
cluster), their wave function is totally symmetric, so every permutation $\pi\in S_m$ has the same trace and only its number of cycles matters
in Eq.~\eqref{eq:Zxi}. The sum over $S_m$ is then the one-row polynomial of Sec.~\ref{sec:theory},
\begin{equation}\label{eq:Pm}
\sum_{\pi\in S_m}\xi^{\,m-c(\pi)}=P_m(\xi)=\prod_{k=0}^{m-1}(1+k\xi).
\end{equation}
\emph{(b) Particles in different states.} If the particles occupy distinct, orthogonal states, every permutation other than the identity has
zero trace: they do not exchange and contribute a factor independent of $\xi$.

There are two possibilities, according to the relative importance of these two contributions.

\emph{Unbound class (thermal excitation).} Consider independent particles with a non-degenerate lowest level and a highly degenerate excited
level (degeneracy $g_1$, gap $\varepsilon$), as for free particles in a box or a trap. With $m$ particles in the lowest level and $N-m$ in the excited
one, the former exchange as in (a) and give $P_m(\xi)/m!$. For $g_1\gg N$ the latter almost always sit in different states, as in (b); each brings
a factor $g_1e^{-\varepsilon/T}$, and the $1/(N-m)!$ removes their relabellings. Summing over $m$,
\begin{equation}\label{eq:unbound}
Z^{\mathrm{unb}}_N(\xi,t)=\sum_{m=0}^{N}\frac{t^{N-m}}{(N-m)!}\,\frac{P_m(\xi)}{m!},\qquad t=g_1e^{-\varepsilon/T}.
\end{equation}
Temperature enters only through $t$: at low $T$ all particles are in the lowest level and the zeros sit on the fences; as $t$ grows, two real zeros
approach each other and collide at a point $(\xi^*,t^*)$ where the polynomial has a double root,
$Z^{\mathrm{unb}}_N(\xi^*,t^*)=0$ and $\partial_\xi Z^{\mathrm{unb}}_N(\xi^*,t^*)=0$: two equations that fix both as pure numbers, which we solve
numerically (Table~\ref{tab:classes}). For $N=3$, $6Z^{\mathrm{unb}}_3=2\xi^2+3(1+t)\xi+(1+t)^3$, and the vanishing discriminant gives $t^*=1/8$ and $\xi^*=-27/32$. These pure numbers reproduce the births of non-interacting particles in a box or a trap to
$0.004$--$0.015$; the residual comes from the finite degeneracy $g_1$.

\emph{Bound class (dissociation).} Consider instead a bound cluster of all $N$ particles in a totally symmetric state, competing with the
dissociated gas. The cluster gives $P_N(\xi)$, by (a); in the gas the particles are far apart and do not exchange, by (b). Hence
$Z_N(\xi,\beta)\propto P_N(\xi)+w(T)$, where $w(T)>0$, the ratio of the gas to the cluster weight, does not depend on $\xi$ and grows with $T$.
The real zeros are the solutions of $P_N(\xi)=-w$, i.e.\ the intersections of the curve $P_N(\xi)$ with the horizontal line at height $-w$.
As $T$ rises the line moves down, and two zeros merge, leaving the real axis as a complex pair, when the line touches a negative local minimum of $P_N$:
\begin{equation}\label{eq:bound}
P_N'(\xi^*)=0,\qquad P_N(\xi^*)<0,\qquad w(T^*)=|P_N(\xi^*)|.
\end{equation}
For $N=3$, $P_3=(1+\xi)(1+2\xi)$ has its minimum $-1/8$ at $\xi^*=-3/4$, so the pair is born when $w=1/8$; for $N=4$, $\xi^*=-0.4108$.

\begin{table}[t]
\caption{Birth points $\xi^*$ of complex pairs in the two classes: collision points of Eq.~\eqref{eq:unbound} (unbound) and critical points
of Eq.~\eqref{eq:bound} (bound). Each row refers to a complex-conjugate pair of zeros; for $N\ge5$ several pairs are born, numbered from the most negative one. The values are
exact roots, given to four decimals; for $N=3$ they are $-27/32$ and $-3/4$.}
\label{tab:classes}
\begin{ruledtabular}
\begin{tabular}{cccc}
$N$ & pair & unbound & bound\\
\hline
3 & 1 & $-0.8438$ & $-0.7500$\\
4 & 1 & $-0.4493$ & $-0.4108$\\
5 & 1 & $-0.8873$ & $-0.8464$\\
  & 2 & $-0.3082$ & $-0.2865$\\
6 & 1 & $-0.4599$ & $-0.4408$\\
  & 2 & $-0.2349$ & $-0.2208$\\
8 & 1 & $-0.4668$ & $-0.4544$\\
  & 2 & $-0.2371$ & $-0.2290$\\
  & 3 & $-0.1595$ & $-0.1520$\\
\end{tabular}
\end{ruledtabular}
\end{table}

More generally, when two fragmentation channels $A$ and $B$ (sets of clusters with $\sum_i n_i=N$) exchange dominance at $T^*$,
$Z_N(\xi,\beta)\propto P_A(\xi)+w(T)P_B(\xi)$ with $P_A=\prod_iP_{n_i}$, and the births sit at the critical points of $\mathcal R=P_A/P_B$ with
$\mathcal R<0$ (e.g.\ $-0.4226$ for two competing dimers, $N=4$): the double-root conditions $Z_N=0$ and $\partial_\xi Z_N=0$ eliminate $w$ and give $\mathcal R'(\xi^*)=0$, and Eq.~\eqref{eq:bound} is the case $P_B=1$.

In both classes the temperature enters through a single ratio $w(T)\propto e^{-\Delta E/T}$, where $\Delta E$
is the energy difference between the competing channels: the gap $\varepsilon$ in the unbound class ($w=t$), the dissociation energy of the cluster
in the bound class. The birth is then an exact threshold, $w(T^*)=w^*$, with $w^*$ a combinatorial number ($w^*=|\mathcal R(\xi^*)|$ for two
channels, e.g.\ $1/8$ for $N=3$). Regarding $Z_N$ as a function of $\xi$ and $w$, and expanding it to second order in $\xi-\xi^*$ and to
first order in $w-w^*$ around the birth point, $Z_N\simeq\frac12(\partial^2Z_N/\partial\xi^2)(\xi-\xi^*)^2+(\partial Z_N/\partial w)(w-w^*)$, and using
$w-w^*\simeq w^*\Delta E\,(T-T^*)/T^{*2}$ gives
\begin{equation}\label{eq:slope}
\begin{aligned}
(\operatorname{Im}z)^2&=\gamma\,\Delta E\,\frac{T-T^*}{T^{*2}},\\
\gamma&=2w^*\left|\frac{\partial Z_N/\partial w}{\partial^2Z_N/\partial\xi^2}\right|_{(\xi^*,w^*)}.
\end{aligned}
\end{equation}
For two channels, $Z_N\propto P_B(\mathcal R+w)$, so that $\partial Z_N/\partial w\propto P_B$ and $\partial^2Z_N/\partial\xi^2\propto P_B\,\mathcal R''$ at
the birth point, and $\gamma=2|\mathcal R(\xi^*)|/|\mathcal R''(\xi^*)|$, where $\mathcal R''=d^2\mathcal R/d\xi^2$; for $N=3$,
$\mathcal R=P_3=1+3\xi+2\xi^2$ and $\gamma=2\cdot\tfrac18/4=1/16$. The slope of $(\operatorname{Im}z)^2$ thus measures
$\Delta E$, and once $\Delta E$ is known the threshold condition gives the degeneracy (e.g.\ $g_1=t^*e^{\varepsilon/T^*}$), i.e.\ the entropy of the
excited channel. The deviation of the measured birth point from the predicted $\xi^*$ indicates that more than two channels compete, and therefore
when Eq.~\eqref{eq:slope} should not be used quantitatively.

\begin{figure*}[t]
\centering
\includegraphics[width=\textwidth]{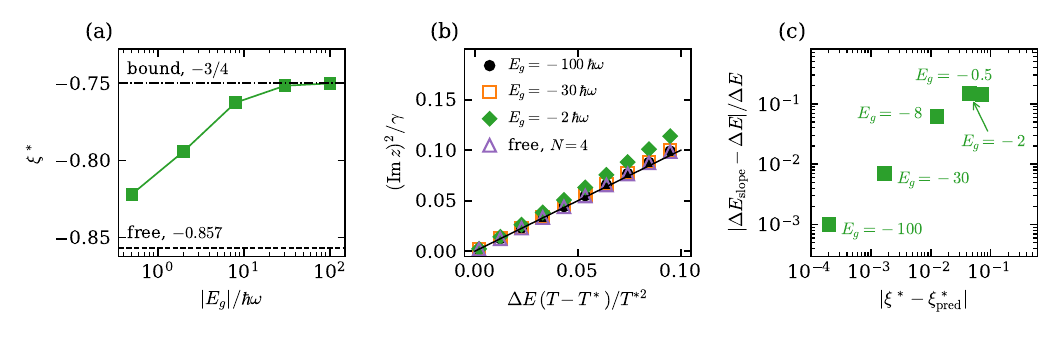}
\caption{Births of complex pairs. (a) Three unitary bosons in a harmonic trap: birth point versus the energy $E_g$ of the ground Efimov
trimer; dashed: free particles in the trap; dash-dotted: bound class, Eq.~\eqref{eq:bound}. (b) $(\operatorname{Im}z)^2/\gamma$ versus
$\Delta E\,(T-T^*)/T^{*2}$ just above the birth for the trimer and for free particles in the trap (unbound class); line: Eq.~\eqref{eq:slope}. (c)
Relative deviation of the energy obtained from the slope, Eq.~\eqref{eq:slope}, from the exact $\Delta E$ versus the distance $|\xi^*-\xi^*_{\mathrm{pred}}|$ of the observed birth point from
the two-channel prediction, for the trimer (labelled by $E_g$ in units of $\hbar\omega$).}
\label{fig:births}
\end{figure*}

In Fig.~\ref{fig:births}(a) we test the bound class on a system whose spectrum is known exactly in every symmetry sector
\cite{WernerCastin2006}: three identical particles in an isotropic harmonic trap of frequency $\omega$, interacting through a zero-range potential
at unitarity, i.e.\ with an infinite two-body scattering length, so that the interaction introduces no length scale of its own. After the
centre of mass is separated, the relative motion is solved in hyperspherical coordinates, and the levels are $(s+1+2q)\hbar\omega$, with $q=0,1,\dots$
and $s$ a root of a transcendental hyperangular equation that depends on the symmetry sector and on the total angular momentum $L$ of the relative motion.

The three sectors behave very differently. In the
antisymmetric sector $(1^3)$, with $P_{(1^3)}=(1-\xi)(1-2\xi)$, the wave function vanishes when two particles meet, the zero-range interaction has
no effect, and the levels are those of free particles. In the mixed sector $(2,1)$, with $P_{(2,1)}=1-\xi^2$, the interaction shifts the levels
but binds nothing. In the symmetric sector $(3)$, with $P_{(3)}=(1+\xi)(1+2\xi)$, the equation for $L=0$ has an imaginary root
$s=is_0$, $s_0\simeq1.0062$: this is the Efimov effect \cite{Efimov1970,BraatenHammer2006}, an infinite series of bound trimers whose sizes (root-mean-square hyperradii) grow by the factor
$e^{\pi/s_0}\simeq22.7$ (and whose energies shrink by its square) from one trimer to the next. The series is fixed by a three-body parameter, a
short-distance length $R_t$ that sets the energy $E_g<0$ of the deepest (ground) trimer, in units of $\hbar\omega$ and measured for the relative
motion. Changing $E_g$ therefore switches on a bound, totally symmetric cluster in
one sector only, leaving the other two untouched, which is precisely the situation of the bound class.

As the ground trimer deepens, the birth
point moves from the value $-0.857$ of free particles in the trap to $-0.7502$, i.e.\ to the bound class $-3/4$. The low-temperature drift,
Eq.~\eqref{eq:drift}, is instead exact for every $E_g$, whatever competes at the birth: even for the shallow trimer ($E_g=-2\hbar\omega$), the
departures of the two real zeros from $-1$ and $-\frac12$ give $\Delta_1=7.0006\hbar\omega$ and $\Delta_2=4.776\hbar\omega$, against the exact $7$ and
$4.7727\hbar\omega$, i.e.\ the energies of the fermionic ground states measured from the trimer.

Two further exact consequences follow. Because $P_{(3)}$ vanishes at $\xi=-1$ and $-\tfrac12$, $Z_3(-1,\beta)$ and $Z_3(-\frac12,\beta)$ do not depend on the three-body parameter: the Efimov
trimers are invisible to polarized and to spin-$\tfrac12$ fermions. And at fixed $T$ the zeros are exactly log-periodic in $R_t$, repeating when
$R_t$ is multiplied by $22.7$.

Figures~\ref{fig:births}(b,c) test the slope relation, Eq.~\eqref{eq:slope}. When a single pair of channels competes, it holds to $0.1$--$1\%$. For
the deepest trimer considered ($E_g=-100\hbar\omega$) the slope gives $\Delta E=143.20\hbar\omega$, against the exact $143.12\hbar\omega$; this is
$|E_g|+6.00\,T^*$, the binding energy plus the thermal energy of the dissociated trimer, whose relative motion is a six-dimensional oscillator
with energy $T$ per dimension. For non-interacting particles in the trap (unbound class) the slope returns the level spacing to $\le1\%$, and the threshold condition gives the degeneracy of the first excited level, $g_1=2.86$--$2.96$ against the exact $3$. When several channels compete, as for a
shallow trimer, whose binding energy is comparable to $T^*$, the deviations reach $6$--$15\%$. The deviations grow with the distance
$|\xi^*-\xi^*_{\mathrm{pred}}|$ between the observed birth point and the two-channel prediction [Fig.~\ref{fig:births}(c)]. Since this distance is obtained from the zeros themselves, it indicates when the energy given by the slope can be trusted.

Births can also be followed in a PIMC simulation, with the zeros obtained as described in Sec.~\ref{sec:pimc}. For three $^4$He atoms (potential of Ref.~\cite{Czachorowski2020}, pair-product propagator
\cite{MorresiGarberoglio2025JLTP}) in a periodic box, the trimer competes with the box states of the free atoms, so that the birth temperature depends
on the box side $L$. Without bound states $T^*$ is set by the box gap and scales as $1/(mL^2)$, as for three $^3$He atoms ($0.205$ and $0.091$\,K
for $L=20$ and $30$\,\AA\ in a model with the exact box spectrum). The $^4$He trimer, whose binding energy does not depend on $L$, raises $T^*$
above the free-particle value of the heavier atoms by an amount that grows with $L$: the model gives $0.186$\,K for $L=20$\,\AA, below $^3$He
because of the larger mass, and $0.102$\,K for $L=30$\,\AA, above it.

The simulated birth temperatures are $T^*=0.168\pm0.008$\,K ($^4$He) and $0.217\pm0.019$\,K ($^3$He) for $L=20$\,\AA, and $0.100\pm0.005$\,K ($^4$He) and $0.091\pm0.005$\,K ($^3$He) for $L=30$\,\AA. They follow this trend, although not quantitatively: for $L=20$\,\AA\ the $^4$He value lies $2.2$ standard deviations below the
prediction, and for $L=30$\,\AA\ the difference between the two systems is only $1.3$ standard deviations, so that the reversal is consistent
with the data but not firmly established. In all cases $(\operatorname{Im}z)^2$ grows linearly above $T^*$, as required by Eq.~\eqref{eq:slope}.

\section{The nearest zero and the reach of expansions in $\xi$}\label{sec:radius}

\begin{figure}[t]
\centering
\includegraphics[width=\columnwidth]{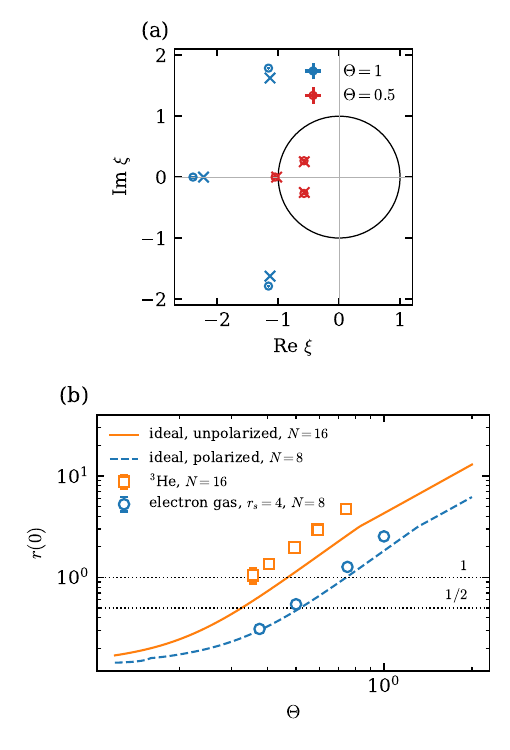}
\caption{(a) Zeros of the spin-polarized electron gas ($r_s=0.5$, $N=4$) from PIMC (symbols) and for the ideal gas (crosses) at $\Theta=1$ and
$0.5$; circle: $|\xi|=1$. (b) Radius of convergence about $\xi_0=0$, Eq.~\eqref{eq:radius}, versus $\Theta$: liquid $^3$He ($N=16$, $8+8$; squares) and
spin-polarized electron gas ($r_s=4$, $N=8$; circles; $\Theta$ in units of the unpolarized Fermi temperature, see text) from PIMC, with the corresponding ideal gases (solid: unpolarized, $N=16$; dashed: polarized,
$N=8$); dotted: $r=1$, the threshold for reaching the fermionic limit $\xi=-1$, and $r=\frac12$, the threshold for reaching $\xi=-\frac12$,
i.e.\ spin-$\frac12$ electrons summed over spin orientations [Eq.~\eqref{eq:SUj}] for the electron gas.}
\label{fig:abinitio}
\end{figure}

In this section we use the nearest zero to determine down to which temperature an expansion about $\xi=0$ reaches the physical fermions: first for ideal fermions, then from PIMC simulations of the electron gas at $r_s=0.5$ and $4$ and of liquid $^3$He. For the electron gas, $r_s$ is the Wigner--Seitz radius in units of the Bohr radius $a_0$, $4\pi(r_sa_0)^3/3=1/n$ with $n$ the electron density, and $\Theta=T/T_F$, with $T_F=\hbar^2(3\pi^2n)^{2/3}/2m$ the Fermi temperature of the unpolarized gas; we keep this convention also for the spin-polarized systems below.

We begin with ideal fermions, whose zeros follow exactly from the recursion of Sec.~\ref{sec:ideal}. For the spin-unpolarized gas studied in Ref.~\cite{Dornheim2026PRR}, exchanges occur only within each spin species, so that
$Z_N(\xi,\beta)=Z_{N/2}(\xi,\beta)^2$. The radius $r(0)$ obtained from Eq.~\eqref{eq:radius} [Fig.~\ref{fig:abinitio}(b), solid line] is larger than one for $\Theta\ge0.5$
($1.28$ and $1.14$ for $N=8$ and $16$ at $\Theta=0.5$), consistently with the radii larger than one found there for the interacting gas, and it decreases towards unity as the
temperature is lowered, as anticipated in Ref.~\cite{Dornheim2026PRR}.

Since the zeros themselves, and not only the first Taylor
coefficients, are available, Eq.~\eqref{eq:radius} extends this picture to lower temperatures: $r(0)$
reaches one at $\Theta\approx0.43$--$0.47$ and tends to $1/(N/2-1)$ as $T\to0$, when the zeros approach the fences. Near $\Theta=0.5$ the nearest zeros form a
complex pair, consistent with the oscillating Taylor coefficients reported in Ref.~\cite{Dornheim2026PRR}. For the ideal spin-unpolarized gas at larger $N$, the threshold decreases slowly, $\Theta=0.472$, $0.469$, $0.464$, $0.459$ and $0.455$ for $N/2=16$, $32$, $64$, $128$ and $256$ particles per spin component, and
extrapolates linearly in $N^{-1/3}$ to $0.438$. This is within $1\%$ of $\Theta_c=0.436$, the temperature at which $\xi_c$ of
Eq.~\eqref{eq:xic}, evaluated at the density of one spin component, reaches one, as expected from the accumulation of the zeros near the circle
$|\xi|=\xi_c$ (Sec.~\ref{sec:ideal}): as $N$ grows, $r(0)$ tends to $\xi_c$ from below (Appendix~\ref{app:stokes}), so that the threshold approaches $\Theta_c$ from above, and $\xi_c$ exceeds one only for $T>T_0$. The extrapolation therefore
indicates that, in the thermodynamic limit, an expansion about $\xi=0$ reaches the ideal fermions only above the
condensation temperature $T_0$ of bosons of the same mass at the density of one spin component, and fails below it because the bosonic side
of the expansion condenses.

For spin-polarized electrons at $r_s=0.5$ ($N=4$ and $6$, $\xi$ between $-1$ and
$4$, $P=40$ and $80$ imaginary-time slices at $\Theta=1$ and $0.5$) the Coulomb repulsion pushes the zeros outwards at $\Theta=1$ [Fig.~\ref{fig:abinitio}(a)], and the average sign at $\xi=-1$ reconstructed
from the runs at $\xi>0$ alone, $0.168\pm0.004$ ($N=4$) and $0.081\pm0.005$ ($N=6$), agrees with direct simulations ($0.166$, $0.083$). At
$\Theta=0.5$ the nearest pair lies inside the unit disk ($|z|=0.64$), so that an expansion about $\xi=0$ does not converge at $\xi=-1$; the
reconstructed sign for $N=4$, $0.002\pm0.004$ (ideal gas: $0.0012$), then has an error comparable to its value, the sign problem seen through Eq.~\eqref{eq:sign}.

The electron gas at $r_s=4$ is strongly correlated. For $N=8$ spin-polarized electrons ($\Theta=0.375$--$1$, primitive action with
$\tau=0.1$\,Ha$^{-1}$, $\xi=0.25$--$2$; halving $\tau$ at $\Theta=0.5$ leaves $r(0)$ unchanged within errors) the complete polynomial is sampled, and the $\chi^2$ test of Sec.~\ref{sec:pimc} rescales the statistical errors by factors $1$--$2$. The
Coulomb repulsion again pushes the zeros outwards, by a factor $1.4$ at $\Theta=1$ that decreases to $1.15$ at $\Theta=0.5$
[Fig.~\ref{fig:abinitio}(b)].

By Eq.~\eqref{eq:SUj}, the $r_s=4$ runs give the partition functions of two physical systems: spin-polarized electrons at $\xi=-1$, reachable
by expansion about $\xi=0$ when $r(0)>1$, i.e.\ down to $\Theta\approx0.68$ (ideal gas: $0.74$; these are $0.43$ and $0.47$ if $\Theta$ is referred to the polarized Fermi temperature), and spin-$\frac12$ electrons with fluctuating total spin, i.e.\ summed over all spin sectors (see Sec.~\ref{sec:species}),
at $\xi=-\frac12$, reachable when $r(0)>\frac12$, i.e.\ down to $\Theta\approx0.48$ (ideal gas: $0.52$). At $\Theta=1$ the average sign at
$\xi=-0.3$ predicted from the runs at $\xi>0$, $0.619\pm0.002$, agrees with the direct simulations, $0.627\pm0.003$ and $0.626\pm0.003$, to about
$2\sigma$; below the thresholds the predicted signs at $\xi=-1$ become erratic, as expected.

Finally, liquid $^3$He is a strongly interacting realization of the same situation, studied with a parametrized partition function in
Ref.~\cite{MorresiGarberoglio2025PRB}. Following Refs.~\cite{MorresiGarberoglio2025PRB,MorresiGarberoglio2025JLTP}, we simulated $N=16$ atoms with fixed populations, $8+8$ (exchanges only within each spin component, so that $\xi=-1$ gives the
unpolarized fermions), at
the equilibrium density $\rho=0.0163$\,\AA$^{-3}$ with the potential of Ref.~\cite{Czachorowski2020} and the corresponding pair-product propagator
($\tau=1/44$\,K$^{-1}$), at five temperatures between $1.76$ and $3.67$\,K and $\xi=0.25$, $0.5$, $1$, $2$ ($1.6\times10^5$ steps per run). The $\chi^2$ test of Sec.~\ref{sec:pimc} rescales the statistical errors by factors $4$--$7$; it also revealed
that runs four times shorter had not equilibrated the exchange sector. Beyond the tabulated range of internuclear distances (larger than $5.05$\,\AA) the primitive approximation is used; for two atoms in the same box this gives an exchange probability $0.059\pm0.002$,
against $0.057\pm0.002$ in the $\tau\to0$ limit of the primitive action. All exchange orders up to $K=14$ are sampled.
The repulsive core suppresses exchange and pushes the zeros outwards by a factor $1.7$--$1.9$ with respect to the ideal gas of the same mass and density
[Fig.~\ref{fig:abinitio}(b), with $\Theta=T/T_F$ and $T_F=\hbar^2(3\pi^2\rho)^{2/3}/2m$, $T_F=4.95$\,K, the Fermi temperature of the unpolarized ideal liquid
and of each spin component at its own density $\rho/2$].
As a consequence $r(0)$ reaches one at
$T\approx1.7\pm0.2$\,K ($\Theta\approx0.35$), at the edge of the simulated range ($r(0)=1.05\pm0.18$ at $1.76$\,K), instead of $2.3$\,K for the ideal gas. These values refer to $N=16$; for the ideal gas the threshold moves
only from $\Theta=0.435$ to $0.468$ between $N=8$ and $16$, so the shift caused by the interaction is much larger than the finite-size effect. The ideal threshold is close to $T_0=2.16$\,K of
Bose particles with the $^3$He mass at the density of one spin component, and the interacting one is about $0.8\,T_0$, a reduction comparable to
that of the superfluid transition of liquid $^4$He with respect to its ideal value ($T_\lambda=2.17$\,K, $T_\lambda/T_0\approx0.7$). Above this temperature the runs at $\xi>0$ are predictive: at
$\xi=-0.3$ they give $\langle s\rangle=0.9738\pm0.0005$ and $0.9161\pm0.0021$ at $3.67$ and $2.93$\,K, against $0.9707\pm0.0019$ and $0.9201\pm0.0045$
from direct simulations.

\section{Conclusions}\label{sec:concl}

While the exchange parameter $\xi$ is fictitious, the Lee--Yang zeros of $Z_N(\xi,\beta)$ are not devoid of physical meaning. Their pattern is
fixed by the permutation group, independently of the interaction, and their position within this pattern measures physical quantities. The
three results of this work can be summarized as follows.

(i) At the points $\xi=-1/j$, $Z_N(\xi,\beta)$ equals, with or without interactions, up to the factor $j^{-N}$, the partition function of fermions with $j$ internal states ($j$-component fermions; for non-interacting particles see Ref.~\cite{ChinChaudhary2026}); these points are therefore fences that
real zeros never cross. At low
temperature each zero leaves its fence at a rate set by the ground-state energy difference between $j$-component fermions and bosons. For two
helium atoms the single zero returns the binding energy of the $^4$He dimer and the $^3$He--$^3$He scattering length, and for three particles
with an Efimov spectrum the energy of the trimer, to $0.01$--$0.2\%$. Since the amplitude of this drift is the fermionic sign, it is a tool for
exactly solvable systems rather than for simulations.

(ii) Complex pairs are born at points fixed by the combinatorics of the permutation group, in two classes that distinguish independent particles
from bound clusters, and the birth temperature and the slope of the imaginary part give the energy and the degeneracy of the competing channels.
The energy obtained from the slope is accurate to $0.1$--$1\%$ when two channels compete, and the shift of the birth point signals when they do not; in a simulation of the
$^4$He trimer the birth temperatures follow the competition between the trimer and the box states.

(iii) The nearest zero sets the radius of convergence of expansions in $\xi$, and it can be obtained from simulations at $\xi>0$ alone. It
therefore determines down to which temperature an expansion about $\xi=0$ reaches the physical fermions, and indicates how well conditioned
the extrapolations used in PIMC simulations are \cite{Xiong2022JCP,Dornheim2023JCP,Dornheim2026PRR,MorresiGarberoglio2025PRB}. In liquid $^3$He and in the electron gas at $r_s=4$ the repulsion
suppresses exchange, pushes the zeros outwards and lowers this temperature with respect to the ideal gas ($\Theta\approx0.35$ against $0.47$ for
$^3$He). Since the fences $-1/j$ approach $\xi=0$ as $j$ grows, at a given total density $j$-component fermions are within reach down to lower temperatures than
spin-polarized ones. This reflects their lower degeneracy: in units of the Fermi temperature of one component at its own density the thresholds are comparable, and for the ideal gas in the thermodynamic limit they coincide ($\Theta_c\simeq0.436$).

The main limitation of the simulations analysed here is their size, from two to sixteen particles: all the coefficients of $Z_{N,\beta}(\xi)$ are needed to locate all the zeros, while those of high order, which correspond to permutations
with many exchanges, are sampled less and less often as $N$ grows, so that the thresholds of point (iii) refer to $N=8$ and $16$. For the ideal gas they converge slowly to the Bose condensation temperature;
how they move for interacting systems remains to be established.

A single zero, however, requires only the orders that carry appreciable weight. For free particles the zeros approach the grand-canonical condensation point $\xi_c$, and in the same way the superfluid transition of liquid $^4$He becomes visible in the leading zero: in simulations of $N=32$--$128$ atoms at $\rho=0.02186$\,\AA$^{-3}$, with runs at $\xi=1$, $1.5$ and $2$ combined by multi-histogram re-weighting (Sec.~\ref{sec:pimc}), which sample exchange orders up to $K\approx60$ ($\xi=1$) and $K\approx100$ ($\xi=1.5$, $2$), and give the same nearest zero within its statistical error, the zero closest to $\xi=1$ reaches $\operatorname{Re}\xi\simeq1$ near $T_\lambda$ and approaches the real axis as $N$ grows ($\operatorname{Im}z=0.49$, $0.37$ and $0.22$ at $2.18$\,K for $N=32$, $64$ and $128$). These results, and their relation to the superfluid fraction, will be reported separately. Leading-zero estimators based on high-order cumulants \cite{FlindtGarrahan2013}, which assume one or two dominant pairs of zeros, proved less robust than re-weighting, and fail for the ideal gas, whose zeros lie close together. Whether the threshold found for liquid $^3$He is likewise set by the superfluid transition of the corresponding
bosons ($\xi=1$) can be tested by computing their superfluid fraction.

\begin{acknowledgments}
This work has been inspired by Prof.\ Xin-Zheng Li and by the interaction with his students. The analysis and simulation codes were
developed with the assistance of Claude (Anthropic); the authors take full responsibility for all results.
\end{acknowledgments}

\section*{Data availability}
The data that support the findings of this article are available from the authors upon reasonable request.

\appendix
\section{Derivation of the drift law}\label{app:derivations}

With $Z_N=Z^{\mathrm B}P_{(N)}/N!+R$ as in Sec.~\ref{sec:theory}, near the simple root $-1/j$ of $P_{(N)}$ and to first order in $R/Z^{\mathrm B}(\beta)$,
\begin{equation}
z_j+\frac1j\simeq-\frac{N!\,R(-1/j,\beta)}{Z^{\mathrm B}(\beta)\,P_{(N)}'(-1/j)}.
\end{equation}
Since $P_{(N)}(-1/j)=0$, $R(-1/j,\beta)=Z_N(-1/j,\beta)=j^{-N}Z^{\mathrm F,(j)}_N(\beta)$ by Eq.~\eqref{eq:SUj}, and
$P_{(N)}'(-1/j)=j\prod_{k\ne j}(1-k/j)=(-1)^{N-1-j}\,j^{3-N}(j-1)!\,(N-1-j)!$. Together these give Eq.~\eqref{eq:drift}; at low $T$,
$Z^{\mathrm F,(j)}_N(\beta)/Z^{\mathrm B}(\beta)\simeq g_j\,e^{-\Delta_j/T}$ for a non-degenerate bosonic ground state.

\section{Accumulation of the zeros near $|\xi|=\xi_c$}\label{app:stokes}

The near-circular accumulation of the complex zeros of the ideal-gas $Z_{N,\beta}(\xi)$ in Fig.~\ref{fig:pinching} follows from a continuum saddle-point argument for the large-$N$ asymptotics of $(1/N)\ln Z_{N,\beta}(\xi)$. With $u=\xi e^{\beta\mu}$, the continuum approximation to Eq.~\eqref{eq:GC} has a thermal saddle obeying $\mathrm{Li}_{3/2}(u)=(\xi/\xi_c)\zeta(3/2)$, where $\mathrm{Li}_{s}$ is the polylogarithm and $\xi_c$ is given by Eq.~\eqref{eq:xic}, and a condensed saddle at $u=1$. Their free energies per particle are $f_n=\ln\xi-\ln u+(\xi_c/\xi)\,\mathrm{Li}_{5/2}(u)/\zeta(3/2)$ and $f_c=\ln\xi+(\xi_c/\xi)\,\zeta(5/2)/\zeta(3/2)$.

The principal sheet of $\mathrm{Li}_{3/2}$ continues to $|u|>1$ off the cut $[1,\infty)$. On this continuation the curve $\operatorname{Re}(f_n-f_c)=0$, along which the two saddles have equal weight (an anti-Stokes line), is a simple closed curve surrounding the origin. It starts at $+\xi_c$ and intersects the negative axis at $\xi_*$, determined by $\ln r=[\mathrm{Li}_{5/2}(-r)-\zeta(5/2)]/\mathrm{Li}_{3/2}(-r)$ with $r>1$ and $\xi_*/\xi_c=\mathrm{Li}_{3/2}(-r)/\zeta(3/2)$, numerically $\xi_*/\xi_c\simeq-1.0537$. Along the curve $1\le|\xi|/\xi_c\le1.0537$, so it lies close to the circle $|\xi|=\xi_c$, in agreement with the $N=128$ moduli of Fig.~\ref{fig:pinching}. The complex pairs are still born between adjacent fences and only afterwards move onto this curve; $\xi_*$ is an intersection of the accumulation curve with the negative axis, not a birth point, and real zeros remain pinned at those fences $-1/j$ for which $1/j>|\xi_*|$.

Exact zeros of larger systems at the same density support this picture. For $N=256$ and $512$ the median modulus of the complex zeros is $1.046\,\xi_c$ and $1.048\,\xi_c$ at $1$\,K, and $1.053\,\xi_c$ and $1.050\,\xi_c$ at $2$\,K, and the leftmost complex zeros move towards $\xi_*$ rather than towards $-\xi_c$: at $2$\,K their real parts differ from $\xi_*$ by $0.016$ ($N=128$), $0.009$ and $0.005$, while at $1$\,K they lie between the fence $-1/5$ and $\xi_*$, at $\operatorname{Re}\xi=-0.196$ and $-0.193$. Near $+\xi_c$, where convergence is slowest, the zeros closest to the origin still lie inside the circle, at $|z|=0.70\,\xi_c$ and $0.76\,\xi_c$ ($1$\,K) and $0.84\,\xi_c$ and $0.87\,\xi_c$ ($2$\,K) for $N=256$ and $512$, and move outwards as $N$ grows: $r(0)$ thus tends to $\xi_c$ from below.

\bibliography{refs}

\end{document}